\documentclass[reqno,tbtags,intlimits,a4paper,oneside,12pt]{amsart}
\usepackage[cp1251]{inputenc}%
\usepackage[english]{babel}
\usepackage{amssymb,upref,calc,url}
\usepackage[mathscr]{eucal}
\usepackage{graphicx}
\usepackage{amsmath,amscd,amsthm,verbatim}
\usepackage[all]{xy}
\usepackage[in]{fullpage}
\newtheorem{thm}{\hskip\parindent Theorem}[section]
\newtheorem{lem}[thm]{\hskip\parindent Lemma}

\newtheorem{cor}[thm]{\hskip\parindent Corollary}
\newtheorem{rem}[thm]{\hskip\parindent Remark}

\theoremstyle{definition}
\newtheorem{dfn}{\hskip\parindent Definition}[section]
\DeclareMathOperator{\res}{res}

\begin{document}

\title{Korteweg--de Vries dynamical systems on the universal space of hyperelliptic Jacobians}
\author{E.\,Yu.~Bunkova}
\address{Steklov Mathematical Institute of Russian Academy of Sciences, Moscow, Russia}
\email{bunkova@mi-ras.ru}

\begin{abstract}
In our recent works we have found a set of explicitly defined polynomial dynamical systems that are closely related to the Korteweg--de Vries hierarchy. In this work we investigate the relation of these dynamical systems to dynamical systems on the universal space of hyperelliptic Jacobians introduced by V.\,M.\,Buchstaber, V.\,Z.\,Enolskii and D.\,V.\,Leikin in 1997. We find a direct connection, thus connecting the latter systems to the Korteweg--de Vries hierarchy. We also find a formula expressing the coefficients of the related hyperelliptic curve in our coordinates that is quite useful in calculations.
\end{abstract} \maketitle

\section{Introduction} \label{S0}

In \cite{BB24} we have introduced polynomial dynamical systems associated with differentiations of the field of genus $g$ hyperelliptic functions. In a $3g$-dimensional complex space with coordinates $b_{i,j}$, where $i \in \{ 1, 2, 3 \}$ and $j$ are odd positive integers not greater than~$2g-1$, these dynamical systems are given by differentiations with respect to explicitly defined vector fields $\mathcal{D}_k$, where $k$ are odd positive integers not greater than~$2g-1$, namely
\begin{equation} \label{D1}
\mathcal{D}_1 = \sum_j  b_{2,j} {\partial \over \partial b_{1,j}} +
b_{3,j} {\partial \over \partial b_{2,j}} + 4 \left( 2 b_{1,1} b_{2,j} + b_{2,1} b_{1,j} + b_{2,j+2} \right) {\partial \over \partial b_{3,j}} 
\end{equation}
and for $k>1$
\begin{equation} \label{Dk}
\mathcal{D}_k = \sum_j  a_{1,j,k} {\partial \over \partial b_{1,j}} +
\mathcal{D}_1(a_{1,j,k}) {\partial \over \partial b_{2,j}} + \mathcal{D}_1(\mathcal{D}_1(a_{1,j,k}))) {\partial \over \partial b_{3,j}},
\end{equation}
where the sums are for odd positive integers $j$ not greater than~$2g-1$ and
\[
 a_{1,j,k} = b_{2,j+k-1} + \sum_{s=1}^{(k-1)/2} b_{2,2s-1} b_{1, j+k-2s-1} -  b_{1,2s-1} b_{2,j+k-2s-1}.
\]
These formulas correspond to Theorem 3.4 in \cite{BB24}. We assume $b_{i,j} = 0$ if the indices are out of range.

In \cite{BB26} we have demonstrated a direct relation of these polynomial dynamical systems with the Korteweg--de Vries hierarchy. Therefore we call them the Korteweg--de Vries dynamical systems. We note the important properties $a_{1,j,k} = a_{1,k,j}$ and $[\mathcal{D}_1, \mathcal{D}_k] = 0$, see Section 5 in \cite{BB26}. 

In this work we compare the Korteweg--de Vries dynamical systems with dynamical systems on the universal space of hyperelliptic Jacobians introduced in Section 5.3 in \cite{BELB}. We find a direct connection.

In Corollary \ref{corfor} we find the explicit formula expressing the coefficients of the hyperelliptic curve determining the universal space of hyperelliptic Jacobians in terms of the coordinates $b_{i,j}$, where $i \in \{ 1, 2, 3 \}$ and $j$ are odd positive integers not greater than~$2g-1$.

\section{Dynamical systems on the universal space of hyperelliptic Jacobians} \label{S1}

We consider the system of equations (5.15) in \cite{BELB}. In our notations, we obtain the equations of the following Lemma. Therefore, the dynamical systems on the universal space of hyperelliptic Jacobians, introduced in \cite{BELB}, coincide with the Korteweg--de Vries dynamical systems, and the formulas \eqref{D1} and \eqref{Dk} give explicit expressions for the vector fields determining these dynamical systems.

\begin{lem} \label{lem21} The vector fields $\mathcal{D}_k$, where $k$ are odd positive integers not greater than~$2g-1$, satisfy the system of equations
\begin{align}
&\mathcal{D}_1 b_{1,j} = b_{2,j}, \qquad \mathcal{D}_1 b_{2,j} = b_{3,j}, \qquad \mathcal{D}_1 b_{3,j} = 4 \left( 2 b_{1,1} b_{2,j} + b_{2,1} b_{1,j} + b_{2,j+2} \right), \label{eD1}\\
&\mathcal{D}_j b_{1,k} - \mathcal{D}_k b_{1,j} = 0, \qquad \mathcal{D}_j b_{2,k} - \mathcal{D}_k b_{2,j} = 0, \qquad \mathcal{D}_j b_{3,k} - \mathcal{D}_k b_{3,j} = 0, \label{eD2}\\
&\mathcal{D}_{j+2} b_{1,k} - \mathcal{D}_{k+2} b_{1,j} = b_{1,k} b_{2,j} - b_{1,j} b_{2,k}, \label{eD3} \\
&\mathcal{D}_{j+2} b_{2,k} - \mathcal{D}_{k+2} b_{2,j} = b_{1,k} b_{3,j} - b_{1,j} b_{3,k}, \nonumber \\
&\mathcal{D}_{j+2} b_{3,k} - \mathcal{D}_{k+2} b_{3,j} = b_{2,k} b_{3,j} - b_{2,j} b_{3,k} + \nonumber \\
& \qquad \qquad \qquad \qquad \qquad \qquad + 4 b_{1,k} (2 b_{1,1} b_{2,j} + b_{2, j+2}) -  4 b_{1,j} (2 b_{1,1} b_{2,k} + b_{2, k+2}). \nonumber
\end{align}
Here $j$ and $k$ are odd positive integers not greater than~$2g-1$, $\mathcal{D}_{2g+1} = 0$ and $b_{1,2g+1} = b_{2,2g+1} = b_{3,2g+1} = 0$.
\end{lem}

\begin{proof}
The equations \eqref{eD1} correspond to \eqref{D1}, equations \eqref{eD2} correspond to the properties $a_{1,j,k} = a_{1,k,j}$ and $[\mathcal{D}_1, \mathcal{D}_k] = 0$ that are proved in Section 5 in \cite{BB26}. For the equation \eqref{eD3} we have 
\[
\mathcal{D}_{j+2} b_{1,k} - \mathcal{D}_{k+2} b_{1,j} = a_{1,j+2,k} - a_{1,j,k+2} = b_{1,k} b_{2,j} - b_{1,j} b_{2,k}.
\]
The remaining equations are obtained by applying the property $[\mathcal{D}_1, \mathcal{D}_k] = 0$ to equation~\eqref{eD3}.
\end{proof}

\begin{cor}[From Proposition 5.5 in \cite{BELB} and Lemma \ref{lem21}] \label{cor22}
Korteweg--de Vries dynamical systems possess $2g$ conserved quantities $\lambda_{2s+4}$ for $s \in \{0,1,\ldots,2g-1\}$ such that
\begin{multline}
4 \lambda_{2s+4} = \sum_{j+k = 2s} b_{2,j} b_{2,k} - 4 b_{1,1} (\delta_{-1,j} - b_{1,j}) (\delta_{-1,k} - b_{1,k}) + \\
+ (\delta_{-1,j} - b_{1,j}) (b_{3,k} + 6 b_{1,1} (\delta_{-1,k} - b_{1,k}) + 2 (\delta_{-1,k+2} - b_{1,k+2})) + \\
+ (\delta_{-1,k} - b_{1,k}) (b_{3,j} + 6 b_{1,1} (\delta_{-1,j} - b_{1,j}) + 2 (\delta_{-1,j+2} - b_{1,j+2})). \label{collam}
\end{multline}
Here the sum is over odd $j$ and $k$ from $-3$ to $2s+3$. We have $\delta_{-1,p} = 1$ for $p=-1$ and $\delta_{-1,p} = 0$ for $p\ne-1$. We have $b_{i,j} = 0$ when $j<0$ or $j>2g-1$.
\end{cor}

\begin{rem}
The conserved quantities $\lambda_{2s+4}$ correspond to the coefficients of an algebraic curve with affine part
\begin{equation} \label{hc}
\{(\zeta,y) \in \mathbb{C}^2  \colon y^2 = \zeta^{2g+1} + \sum_{s=1}^{2g} \lambda_{2s+2} \zeta^{2g-s}\}.
\end{equation}
For the coefficients $\lambda_4, \lambda_6, \ldots, \lambda_{4g}, \lambda_{4g+2}$ such that this curve is hyperelliptic, the hyperelliptic Jacobians considered in~\cite{BELB} are the Jacobian varieties of this curve.
\end{rem}

\begin{cor}[From Corollary \ref{cor22}] \label{corfor}
For $s \in \{1,2,3,\ldots,2g\}$ we have
\begin{multline}
4 \lambda_{2s+2} = 2 b_{3,2s-1} - 12 b_{1,1}  b_{1,2s-1} - 8 b_{1,2s+1} + \\
+ \sum_{j+k=2s-2} - (b_{1,j} b_{3,k} - b_{2,j} b_{2,k} + b_{3,j} b_{1,k}) + 8 b_{1,1} b_{1,j} b_{1,k} + 2 b_{1,j} b_{1,k+2} + 2 b_{1,j+2} b_{1,k},
\end{multline}
the summation is over odd positive integers $j$ not greater than~$2s-3$ and  $k = 2s - j - 2$.
\end{cor}

\begin{cor}[From Corollary \ref{cor22}]
 The expressions $4 \lambda_{2s+2}$ are polynomials in $b_{i,j}$ with integer coefficients.
\end{cor}

\section{Relation to Gelfand--Dickey equations} \label{S2}

We set
\begin{equation} \label{b1}
\mathbf{b}(\xi) =\sum_{s=1}^g b_{1,2s-1} \xi^s,
\end{equation}
and
\begin{align}
\mathbf{b}'(\xi) &= \mathcal{D}_1(\mathbf{b}(\xi)) =\sum_{s=1}^g b_{2,2s-1} \xi^s, \label{sums} &
\mathbf{b}''(\xi) &= \mathcal{D}_1(\mathcal{D}_1(\mathbf{b}(\xi))) =\sum_{s=1}^g b_{3,2s-1} \xi^s. 
\end{align} 

The following equation, in different notations, can be found in Section 5.3 in \cite{BELB}, Theorem 4.1 in \cite{BS} and Theorem 6.7 in \cite{BB22}:
\begin{equation} \label{mx}
4 \mathbf{m}(\xi) = \mathbf{b}'(\xi)^2 + 2 \mathbf{b}''(\xi) (1 - \mathbf{b}(\xi)) + 4 (2 b_{1,1} + \xi^{-1}) (1 - \mathbf{b}(\xi))^2,
\end{equation}
where
\begin{equation}
\mathbf{m}(\xi) = \xi^{-1} + \sum_{s=1}^{2g} \lambda_{2s+2} \xi^s.
\end{equation}
The proof of Proposition 5.5 in \cite{BELB} implies that the expression \eqref{collam} gives the coefficients of the series expansion of equation \eqref{mx}. Theorem 4.2 in \cite{BS} relates the equation \eqref{mx} to the stationary g-KdV equation (see Definition \ref{defgKdV}) and Buchstaber--Shorina operators (see Section \ref{SBS}). In Theorem 6.7 in \cite{BB22} equation \eqref{mx} is used to define a polynomial mapping between the $3g$-dimensional complex space with coordinates $b_{i,j}$ and the $2g$-dimensional complex space with coordinates $\lambda_{2s+2}$.  Thus Corollary \ref{corfor} provides explicit expressions for this polynomial mapping.

According to \cite{GD}, the equations of the KdV hierarchy, see Section \ref{SCL}, can be found as the coefficients of the series in an asymptotic expansion for the resolvent of the Sturm–Liouville equation. They correspond to the coefficients of the formal power series in odd powers of $\zeta^{-1/2}$
\begin{equation} \label{user}
\mathbf{R} = \sum_{l=0}^\infty {R_l[\varphi] \over \zeta^{l + 1/2}}
\end{equation}
with first coefficient $R_0[\varphi] = 1/2$.
This power series satisfies the equation (eq. (6) in Chapter 2 in \cite{GD})
\begin{equation} \label{GDu}
1 = (\mathbf{R}')^2 - 2 \mathbf{R}'' \mathbf{R} + 4 (\varphi + \zeta) \mathbf{R}^2.
\end{equation}
The series $\mathbf{R}$ also satisfies a third-order linear differential equation
\begin{equation} \label{GDd}
0 = - \mathbf{R}'''  + 4 (\varphi + \zeta) \mathbf{R}' + 2 \varphi' \mathbf{R},
\end{equation}
resulting from the equation \eqref{GDu}, see eq. (7) in Chapter 2 in \cite{GD}.
Equation \eqref{GDd} can be equivalently represented as
\[
0 = \left((\mathbf{R}')^2 - 2 \mathbf{R}'' \mathbf{R} + 4 (\varphi + \zeta) \mathbf{R}^2 \right)',
\]
that is (see eq. (1.2) in \cite{GD2})
\begin{equation} \label{difeq}
\mathbf{c}(\zeta^{-1}) = (\mathbf{R}')^2 - 2 \mathbf{R}'' \mathbf{R} + 4 (\varphi + \zeta) \mathbf{R}^2, 
\end{equation}
where $\mathbf{c}(\zeta^{-1})$ is a formal power series in $1/\zeta$ that is constant with respect to $x$. For solution $\mathbf{R}$ of \eqref{GDu}, the function $\mathbf{R} \cdot \mathbf{a}(\zeta^{-1})$, where $\mathbf{a}(\zeta^{-1})$ is a formal power series in $\zeta^{-1}$, such that $\mathbf{a}(\zeta^{-1})^2 = \mathbf{c}(\zeta^{-1})$, will be a solution to equation \eqref{difeq}.

On the other hand, equation \eqref{difeq} coincides with \eqref{mx} for $\zeta^{-1} = \xi$, $\mathbf{R} = \xi^{1/2} (1 - \mathbf{b}(\xi))/2$ and $\mathbf{c}(\zeta^{-1}) =  \xi \mathbf{m}(\xi)$ and $\varphi = 2 b_{1,1}$. We conclude that equation \eqref{mx} is equation \eqref{difeq} in the case when the formal power series $\mathbf{c}(\zeta^{-1})$ is finite, that is it is a polynomial in $\zeta^{-1}$.

In our notations this is the polynomial
\begin{equation}
\mathbf{c}(\zeta^{-1}) = 1 + \sum_{s=1}^{2g} \lambda_{2s+2} \zeta^{-s-1}.
\end{equation}
Substituting $\mathbf{c}(\zeta^{-1}) = \mathbf{a}(\zeta^{-1})^2$ and multiplying by $\zeta^{2g+1}$, we obtain
\begin{equation}
\zeta^{2g+1} \mathbf{a}(\zeta^{-1})^2 = \zeta^{2g+1} + \sum_{s=1}^{2g} \lambda_{2s+2} \zeta^{2g-s},
\end{equation}
thus connecting this equation to the hyperelliptic curve \eqref{hc} for $y = \zeta^{g+1/2} \mathbf{a}(\zeta^{-1})$. In \cite{BB26} we have found the coefficients of the power series $\mathbf{a}(\zeta^{-1})$ to correspond to the parameters of the parametric Korteweg--de Vries hierarchy.

\section{A classical construction of the Korteweg--de Vries hierarchy} \label{SCL}

\subsection{The Korteweg--de Vries equation} \text{}

The classical KdV (Korteweg--de Vries \cite{KdV}) equation is
\begin{equation} \label{eq2}
{\partial \over \partial t} \varphi = 6 \varphi \varphi' - \varphi''',
\end{equation}
where $\varphi$ is a function of real variables $x$ and $t = t_3$. The prime means differentiation with respect to $x$.
Denote 
\begin{equation} \label{L0}
 \mathcal{L} = \partial_1^2 - \varphi
\end{equation}
the Schr\"odinger operator with the potential $\varphi$. The second term here means the operator of multiplication by the function $\varphi$. Denote
\[
 A_3 = - 4 \partial_1^3 + 6 \varphi \partial_1 + 3 \varphi'.
\]
Then, as it was first noticed in \cite{Lax}, the KdV equation is equivalent to the condition
\[
\partial_3 \varphi = [\mathcal{L}, A_3],
\]
where the left hand side is the operator of multiplication by the function $\partial_3 \varphi$. Equivalently, we have
\[
[\mathcal{L}, \partial_3 - A_3] = 0.
\]

 The operator $\mathcal{L}$ is symmetric, the operator $A_3$ is anti-symmetric. The operators $\mathcal{L}$ and $A_3$ are homogeneous of degree $2$ and $3$, respectively.

\subsection{The ring of pseudodifferential operators} \label{sec23} \text{} 

A formal pseudodifferential operator of order $N$ is a series
\[
 L = \sum_{k=-\infty}^{N} f_k \partial_1^k.
\]
For given $L$, set
\begin{align*}
\{ L \}_{-} &= \sum_{k=-\infty}^{-1} f_k \partial_1^k, & \{ L \}_{+} &= \sum_{k=0}^{N} f_k \partial_1^k. 
\end{align*}
The set of formal pseudodifferential operators of order $N$ is an associative ring with multiplication given by $\partial_1^{n}  \partial_1^{-m} = \partial_1^{-m} \partial_1^{n} = \partial_1^{n-m}$ and the Leibniz rule (see e.g. \cite{Mir} for details). We have
\begin{equation} \label{star}
[\partial_1, f] = f',
\end{equation}
therefore
\begin{equation} \label{starstar}
[\partial_1^{-1}, f] = - f' \partial_1^{-2} + f'' \partial_1^{-3} - \ldots
\end{equation}
The relation $\mathcal{L}^{1/2} \mathcal{L}^{1/2} = \mathcal{L}$ for $\mathcal{L} = \partial_1^2 - \varphi$ in the ring of pseudodifferential operators determines the pseudodifferential operator
\begin{multline*}
\mathcal{L}^{1/2} = \left(\partial_1^2 - \varphi\right)^{1/2} = \partial_1 - {1 \over 2} \varphi \partial_1^{-1} + {1 \over 4} \varphi' \partial_1^{-2} - {1 \over 8} (\varphi'' + \varphi^2) \partial_1^{-3} + \\ + {1 \over 16} (\varphi''' + 6 \varphi \varphi') \partial_1^{-4} 
- {1 \over 32} (\varphi'''' + 14 \varphi'' \varphi + 11 \varphi'^2 + 2 \varphi^3) \partial_1^{-5} + \ldots
\end{multline*}
This series is calculated using the non-commutative algebra with generators
$\partial_1, \partial_1^{-1}, \varphi, \varphi', \varphi'', \ldots$ and relations $\partial_1 \partial_1^{-1} = 1$ and \eqref{star}, \eqref{starstar}. We denote by $\res L$ the coefficient at $\partial_1^{-1}$ of the pseudodifferential operator $L$. 
For $\mathcal{L}^{k/2} = (\mathcal{L}^{1/2})^k$ denote 
\[
 \varphi_{2k+2} = - 2 \res \mathcal{L}^{(2 k + 1)/2}.
\]
The functions $\varphi_{2k+2}$ are polynomials in $\varphi, \varphi', \ldots, \varphi^{(2k)}$.
We have
\begin{align*}
\varphi_{2} &= \varphi, & 4 \varphi_{4} &= \varphi'' - 3 \varphi^2, & 16 \varphi_{6} &= \varphi'''' - 10 \varphi'' \varphi - 5 \varphi'^2 + 10 \varphi^3.
\end{align*}

The pseudodifferential operator
\begin{equation}
 \mathcal{R} = {1 \over 4} \partial_1^2 - {1 \over 2} \varphi' \partial_1^{-1} - \varphi
\end{equation}
is called the Lenard operator.

\begin{thm}[{\cite[Chapter 2]{GD}}]
 Functions $\varphi_k$ are related by the Lenard operator:
\[
 \partial_1 \varphi_{k+2} = \mathcal{R}(\partial_1 \varphi_k).
\]
\end{thm}

\subsection{The Korteweg--de Vries hierarchy}

\begin{dfn}
 Denote by $\mathcal{U}$ the linear space of anti-symmetric differential operators $A$ such that the commutator $[\mathcal{L}, A]$ is an operator of multiplication by a function.
\end{dfn}

\begin{thm}[\cite{Lax}]
The space $\mathcal{U}$ has a basis $A_1, A_3, A_5, \ldots,$
where $A_k = \partial_1^{k} + \sum P_{k,i} \partial_1^i$ is a homogeneous degree $k$ differential operator of odd order $k$, and $P_{k,i}$ is a differential polynomial in $\varphi$ of degree $k - i$.
\end{thm}

We take (see \cite{Nov} for this operators and \cite{GD} for the general approach)
$A_{2k+1} = \{ L^{(2k+1)/2}\}_{+}$:
\begin{align}
A_1 &= \partial_1, \nonumber \\
A_3 &= \partial_1^3 - {3 \over 2} \varphi \partial_1 - {3 \over 4} \varphi', \label{eqa3} \\
A_5 &= \partial_1^5 - {5 \over 2} \varphi \partial_1^3 - {15 \over 4} \varphi' \partial_1^2 - {5 \over 8} (5 \varphi'' - 3 \varphi^2) \partial_1 - {15 \over 16} (\varphi''' - 2 \varphi \varphi'). \nonumber
\end{align}
This gives 
\[
\partial_1 \varphi_{2k+2} = [\mathcal{L}, A_{2k+1}].
\]

Suppose that $\varphi$ depends on $x$ and an infinite set of variables $t = (t_3, t_5, \ldots)$. The equation
\begin{equation} \label{eq3}
 \partial_{2k-1} \varphi_2 = \partial_1 \varphi_{2k}
\end{equation}
is called the $k$-th higher KdV equation.

\begin{dfn}
The family of equations \eqref{eq3} for all $k$ is called the KdV hierarchy.
\end{dfn}

\begin{dfn}[{\cite[Chapter 3]{GD}}] \label{defgKdV}
The Novikov equation (or higher stationary $g$-KdV equation) is the ordinary differential equation
\begin{equation} \label{Nov}
\partial_1 \left(\varphi_{2g} + \sum_{k=0}^{g-1} a_k \varphi_{2k}\right) = 0
\end{equation}
in $\varphi$, where $a_k$ are constants.
\end{dfn}

\begin{thm}[\cite{GD2}]
A function $\varphi$ is a solution of \eqref{Nov} if and only if it satisfies the relation $\mathcal{R}^g(\varphi')= 0$ for some choice of the integration constants; this choice depends on the constants $a_k$.
\end{thm}

\section{Buchstaber--Shorina operators} \label{SBS}

In \cite{BS}, a family of multidimensional differential operators of order 3, closely related to the Korteweg–de Vries hierarchy, is constructed. It is shown that these operators commute with one another and with the Schr\"odinger operator \eqref{L0}. We give a definition in our notations.

Let $\{ \varphi_2, \varphi_4, \ldots, \varphi_{2g}\} = \{ \varphi_2(T), \varphi_4(T), \ldots, \varphi_{2g}(T)\}$ be a sequence of functions in variables $T = (x, t_3, t_5, \ldots, t_{2g-1}) \in \mathbb{C}^g$. We denote by $\partial_1$ the operator of differentiation with respect to $x$ and by $\partial_{2k-1}$ for $k>1$ the operator of differentiation with respect to $t_{2k-1}$.

\begin{dfn}
The Buchstaber--Shorina operators for a sequence $\{ \varphi_2, \varphi_4, \ldots, \varphi_{2g}\}$ are the operators
\begin{align}
B_{2k+1} &= \partial_{2k-1} \circ \partial_1^2 - {1 \over 2} (\varphi_2 \circ \partial_{2k-1} + \partial_{2k-1} \circ \varphi_2) - {1 \over 4} (\varphi_{2k} \circ \partial_1 + \partial_1 \circ \varphi_{2k}) - \partial_{2k+1}, \label{U}
\end{align}
for $k \in \{1, 2, \ldots, g\}$, where $\partial_{2g+1} = 0$ and ``$\circ$'' denotes operator composition.
\end{dfn}
The operators $B_{2k+1}$ are anti-symmetric and homogeneous. Note that $B_{3} + \partial_{3}$ coincides with the operator $A_3$ given by \eqref{eqa3}. We set $\varphi_{2} = \varphi$. The following Lemma relates such operators to equation \eqref{eq3}.

\begin{lem}[{Lemma 2.1 in \cite{BS}}] \label{lem26}
The commutator $[\mathcal{L}, B_{2k+1} + \partial_{2k+1}]$ is a multiplication operator if and only if $\partial_{2k-1} \varphi_{2} = \partial_1 \varphi_{2k}$.
\end{lem}

Let us consider a mapping $\psi$ that brings $\mathbb{C}^g$ with coordinates $T$ to $\mathbb{C}^{3g}$ with coordinates~$b_{i,j}$ such that $b_{1,j} = {1 \over 2} \varphi_{1+j}(T)$, $b_{2,j} = {1 \over 2} \varphi_{1+j}'(T)$, $b_{3,j} = {1 \over 2} \varphi_{1+j}''(T)$. We remind that prime corresponds to differentiation with respect to $x$. We will require
\[
\mathcal{D}_1(b_{3,j}) = {1 \over 2} \varphi_{1+j}'''(T), 
\]
 which corresponds to condition (3) of Lemma 2.3 in \cite{BS}. Therefore by \eqref{b1} and \eqref{sums} we have 
\begin{align}
\mathbf{b}(\xi) &= {1 \over 2} \sum_{s=1}^g \varphi_{2s} \xi^s, & \mathbf{b}'(\xi) &= {1 \over 2} \sum_{s=1}^g \varphi_{2s}' \xi^s,  & \mathbf{b}''(\xi) &= {1 \over 2} \sum_{s=1}^g \varphi_{2s}'' \xi^s,  & \mathbf{b}'''(\xi) &= {1 \over 2} \sum_{s=1}^g \varphi_{2s}''' \xi^s.
\end{align}

\begin{thm}[{Theorems 3.1 and 4.2 in \cite{BS}}]
The following statements are equivalent:
\begin{enumerate}
 \item The function $\varphi_2$ is a solution of a stationary $g$-KdV equation.
 \item There exists a sequence of functions $\{\varphi_2, \varphi_4, \ldots, \varphi_{2g}\}$ such that the operators $\mathcal{L}$ and $B_{2k+1}$ commute.
 \item There exists a sequence of functions $\{\varphi_2, \varphi_4, \ldots, \varphi_{2g}\}$ such that the following equation holds:
 \[
 \mathbf{b}'''(\xi) + 2 \varphi_2' (1 - \mathbf{b}(\xi)) - 4 (\varphi_2 + \xi^{-1}) \mathbf{b}'(\xi) = 0. 
 \]
 \item There exists a sequence of functions $\{\varphi_2, \varphi_4, \ldots, \varphi_{2g}\}$ and a set of constants $\lambda_4, \lambda_6, \ldots, \lambda_{4g}, \lambda_{4g+2}$ such that equation \eqref{mx} holds for $2 b_{1,1} = \varphi_2$.
\end{enumerate}
\end{thm}

In Section 7 in \cite{BB22} we have introduced polynomial differential Buchstaber--Shorina operators that correspond to Buchstaber--Shorina operators in the coordinates $b_{i,j}$. They are defined using the operators \eqref{D1} and \eqref{Dk}. In Section 8 in \cite{BB22} we give a construction of the polynomial parametric Korteweg--de Vries hierarchy based on these operators.

\end{document}